\documentclass[aip,reprint,jcp,longbibliography,floatfix]{revtex4-2}

\usepackage{amssymb}\usepackage{amsmath}\usepackage{bm}
\usepackage{upgreek}
\usepackage{graphicx}
\usepackage{multirow}
\usepackage{booktabs}
\usepackage{float}
\usepackage{color}
\usepackage[colorlinks=true, linkcolor=blue, urlcolor=blue, citecolor=blue]{hyperref}

\usepackage[utf8]{inputenc}
\usepackage[T1]{fontenc}

\graphicspath{ {fig/} }

\begin{document}

\title{Low-Scaling $G_0W_0$ with Real-Space Resolution of the Identity for Thousands of Atoms}

\author{Ritaj Tyagi}
\email{ritaj.tyagi@physik.uni-regensburg.de}
\affiliation{\mbox{Institute of Theoretical Physics and Regensburg Center for Ultrafast Nanoscopy (RUN),} \mbox{University of Regensburg, 93053 Regensburg, Germany}}
\author{Maximilian Graml}
\affiliation{\mbox{Institute of Theoretical Physics and Regensburg Center for Ultrafast Nanoscopy (RUN),} \mbox{University of Regensburg, 93053 Regensburg, Germany}}
\author{Jan Wilhelm}
\email{jan.wilhelm@physik.uni-regensburg.de}
\affiliation{\mbox{Institute of Theoretical Physics and Regensburg Center for Ultrafast Nanoscopy (RUN),} \mbox{University of Regensburg, 93053 Regensburg, Germany}}
\affiliation{\mbox{Halle-Berlin-Regensburg Cluster of Excellence CCE,} \mbox{University of Regensburg, 93053 Regensburg, Germany}}

\date{\today}


\begin{abstract}
The $GW$ approximation predicts electron addition and removal energies accurately, but its computational cost prohibits its application to many systems of interest. Low-scaling $GW$ algorithms with atom-centered basis sets are limited by the three-center Coulomb integrals of the resolution of the identity (RI), which couple two atomic orbitals and an auxiliary function. The real-space RI (RI-RS) removes this coupling by factorizing the integrals on grid points. Existing RI-RS $GW$ implementations, however, rely on dense matrix algebra. We present a $G_0W_0$ algorithm that combines RI-RS with sparsity: the polarizability and the self-energy are computed on a real-space grid from sparse matrices whose number of non-zero elements grows linearly with system size. The resulting algorithm is up to 40 times faster than a low-scaling $GW$ algorithm based on sparse tensors. For nanographenes with up to 9224 atoms, the cost grows about quadratically with system size, and the $G_0W_0$ calculation of the largest nanographene requires 6705 CPU core hours, less than the preceding semi-local density-functional calculation. This opens a path toward routine quasiparticle calculations for large and disordered systems, such as molecular interfaces, defects, and nanostructures.

\end{abstract} 

\maketitle


\section{Introduction}
\label{sec:intro}

Since its introduction by Hedin\cite{hedin1965new} and its first \textit{ab initio} application by Strinati \textit{et al.},\cite{Strinati1980} the $GW$ approximation has become the standard method for computing quasiparticle energies, i.e., electron addition and removal energies, of molecules and materials.\cite{Hybertsen1986,Aryasetiawan1998,Onida2002,Martin2016,Reining2018,Golze2019,Blase2018,Blase2020,marie2024gw} These energies determine photoemission spectra, the alignment of energy levels at interfaces, and the barriers for charge injection and transport. Over the last decade, the $GW$ approach has been investigated in many directions, for example regarding self-consistency and multiple solutions of the quasiparticle equation,\cite{Marie2023,Schambeck2024} the connection to coupled-cluster theory,\cite{lange2018,toelle2023} vertex corrections,\cite{Romaniello2012,Maggio2017,Foerster2022ExploringG3W2,Marie2026,Bruneval2025PositiveSOSEX} embedding,\cite{Dvorak2019PRM,toelle2021subsystem,Venturella2026ibDET,Nottoli2026GWEmbedding,Duchemin2024PCM} relativistic effects,\cite{Kuehn2015one,holzer2019ionized,foerster2023twocomponent,abraham2024} as well as core-level spectroscopy,\cite{Golze2018,Golze2020,li2022benchmark,Kocklauner2025,PanadesBarrueta2023CDWAC} and its extension to the Bethe--Salpeter equation gives access to optical excitations.\cite{Onida2002,Blase2018,Blase2020,Zhou2026DynamicalBSE,BlaseDuchemin2025SilverClusters,Monino2023,Graml2026,Hillenbrand2025BSE,GarciaBlazquez2025Excitons}

Over the years, $GW$ has been implemented with a variety of basis sets, which largely determine the strengths and limitations of each implementation. Plane-wave implementations, including all-electron variants based on augmented plane waves,\cite{Deslippe2012,Marini2009,Gonze2020a,Klimes2014,govoni2015large,Schlipf2020,Huser2013,Nabok2016,Jiang2013,Friedrich2010,Pashov2020} allow a systematic convergence of the basis set with the plane-wave cutoff, but the slow convergence with the number of unoccupied states makes $GW$ calculations expensive.\cite{bruneval2008accurate,govoni2015large,Altman2024MixedGW} Numeric atom-centered orbitals\cite{Golze2018,Ren/etal:2021,Zhang2026} combine compact all-electron basis sets with high accuracy, but rely on large auxiliary product basis sets and numerically integrated Coulomb integrals.\cite{ren2012} Gaussian basis sets\cite{van2013gw,Franzke2023,RI_RPA_bruneval_molgw,Blase2011,duchemin2020robust,Mejia2022basis,Lei2022,foerster2022quasiparticle,Toelle2024,wilhelm2016,Wilhelm2017,Pasquier2025,Pasquier2026} allow analytic Coulomb integrals and direct comparison with quantum-chemistry methods, and they are therefore widely used for molecules; their convergence for unoccupied states, however, requires diffuse functions, which increase the cost and can lead to numerical instabilities in large systems.\cite{bruneval2020extrapolating,Pasquier2026} Reaching systems with thousands of atoms at the numerical precision of canonical implementations and with moderate computational resources therefore remains a challenge.

In this work, we consider the one-shot $G_0W_0$ approach, in which the quasiparticle energies are computed perturbatively from a single Kohn--Sham (KS) calculation, and which is the most widely used $GW$ flavor for large systems.\cite{Golze2019} Conventional $G_0W_0$ algorithms that evaluate the self-energy on the imaginary axis are restricted to systems with a few hundred atoms because their computational cost scales as $O(N^4)$ with the system size $N$; a fully analytic evaluation of the self-energy even scales as $O(N^6)$. Several deterministic routes have been developed to reach larger systems: massively parallel implementations on CPUs and GPUs,\cite{yu2020gpu,Wu2024Sunway,Zhang2025ExascaleGW} low-rank representations of the polarizability,\cite{govoni2015large} Lanczos-based real-space schemes,\cite{Gao2024} and the space--time method of Rojas, Godby, and Needs,\cite{rojas_1995} which reduces the formal scaling to $O(N^3)$ by computing the polarizability in imaginary time. The space--time method was later reformulated with the projector augmented-wave method and minimax time and frequency grids,\cite{kaltak2014low,liu2016} and also with localized basis sets.\cite{wilhelm2018,foerster2020,forster2021low,duchemin2021,Zhang2026} Local basis functions make the contractions for the polarizability and the self-energy sparse, but the inversion of the dielectric matrix remains a dense $O(N^3)$ step.

In CP2K, the low-scaling $GW$ algorithm combines the space--time method with a Gaussian basis set\cite{wilhelm2018} and the resolution of the identity (RI), also known as density fitting,\cite{Vahtras1993,Weigend1998} with the truncated Coulomb metric.\cite{wilhelm2021,Graml2024} The truncated Coulomb metric keeps the three-center integrals sparse while retaining the accuracy of the Coulomb metric: for the energies of the highest occupied molecular orbital (HOMO) and the lowest unoccupied molecular orbital (LUMO) of the GW100 set,\cite{gw100} the low-scaling algorithm deviates by only 6~meV from canonical implementations.\cite{wilhelm2021} Together with the augmented MOLOPT basis sets, this algorithm enabled $GW$ calculations on nanographenes with 9224 atoms.\cite{Pasquier2026} In this algorithm, however, every step that involves the three-center integrals operates on a sparse tensor with two atomic-orbital (AO) indices and one auxiliary index. The two AO indices remain coupled through the integral, and the number of non-zero tensor elements is large for diffuse basis sets. For a nanographene with 296 atoms and the aug-cc-pVDZ basis set, for example, the three-center integrals alone require 861~GB of memory.\cite{Pasquier2026} Batching the three-center tensor keeps the memory manageable, but the contractions of this tensor for the polarizability and the self-energy, including the communication between parallel processes, remain the most expensive steps.

The three-center integrals originate from the expansion of the product of two AOs, $\phi_\mu(\mathbf r)\phi_\nu(\mathbf r)$, in auxiliary functions,\cite{Whitten1973,Dunlap1979,Vahtras1993} and several variants of and alternatives to this expansion exist. Local RI metrics make the three-center integrals sparse,\cite{Vahtras1993,Jung2005,Reine2008,Luenser2017} the pair-atomic RI restricts the auxiliary functions to the two atoms of the AO pair,\cite{Ihrig2015,foerster2020,Spadetto2023} and the Cholesky decomposition of the Coulomb integrals does not require pre-defined auxiliary functions.\cite{Beebe1977,Koch2003} Other methods evaluate the AO product at real-space points $\mathbf r_l$, where it factorizes into $\phi_\mu(\mathbf r_l)$ and $\phi_\nu(\mathbf r_l)$: pseudospectral and chain-of-spheres methods carry out one of the two integrations numerically on atom-centered real-space grids,\cite{Friesner1985,Neese2009} tensor hypercontraction (THC) fits a matrix that couples pairs of grid points,\cite{Hohenstein2012THC,Parrish2013} and interpolative separable density fitting (ISDF) selects points from a uniform grid and fits one interpolation function for each point.\cite{Lu2015,Hu2017ISDF,Lu2017} THC and ISDF have also been used for random-phase approximation (RPA) correlation-energy and $GW$ quasiparticle calculations.\cite{Lu2017,Gao2020ISDF,Yeh2024,Pokhilko2025,Zhang2026ISDF,Zhou2026LowRank}

The separable or real-space resolution of the identity (RI-RS) combines both ideas: it keeps the auxiliary functions of the RI and factorizes the three-center integrals on a small set of atom-centered real-space grid points $\mathbf r_l$, such that the two AO indices are decoupled.\cite{duchemin2019,duchemin2021} This factorization enables all-electron $G_0W_0$ quasiparticle calculations with cubic scaling for hexagonal boron nitride flakes with up to 1019 atoms.\cite{duchemin2021} In the numeric atom-centered orbital code FHI-aims, RI-RS reproduces $G_0W_0$ HOMO energies from the global RI with the Coulomb metric (RI-V) within 5~meV.\cite{Delesma2024} In the implementation of Duchemin and Blase, the polarizability and the self-energy are computed with dense matrix algebra;\cite{duchemin2021} the computational cost is therefore cubic in system size, as usual for dense matrix--matrix multiplication, and does not benefit from spatial decay. Delesma \textit{et al.} use the three-center integrals from RI-RS in conventional RPA and $GW$ algorithms, which scale as $O(N^4)$.\cite{Delesma2024}

In this work, we combine RI-RS with sparsity. We present a low-scaling $G_0W_0$ algorithm in CP2K in which the three-center integrals in the truncated Coulomb metric are factorized with RI-RS, and in which the polarizability and also the self-energy are evaluated as sparse matrix contractions in the grid representation. The fitting coefficients $Z_{lP}$, indexed by grid point $\mathbf r_l$ and auxiliary RI function $P$, are obtained from independent local fits for every atom, so that they become sparse and their computation scales linearly with system size. Because the grid-by-grid matrices are computed in batches and never stored completely, the memory bottleneck of the three-center tensor disappears. Real-space cutoffs on the AOs and on the Green's function at the grid points, together with grids that are optimized for the system at hand, make the remaining contractions sparse. This goes beyond the RI-RS $GW$ approach of Duchemin and Blase\cite{duchemin2019,duchemin2021} in two respects. First, they fit $Z_{lP}$ in the Coulomb metric, whereas our atom-local fits in the truncated Coulomb metric make $Z_{lP}$ sparse. Second, their implementation does not exploit sparsity or locality, and the decay of the Green's function was proposed there only as a possible further reduction of the scaling,\cite{duchemin2019,duchemin2021} whereas in our algorithm the Green's function, the polarizability, and the screened interaction at the grid points are sparse matrices, such that the contractions for the polarizability and the self-energy involve only $O(N)$ non-zero elements. In addition, instead of grids that are optimized once per chemical element for the isolated atom,\cite{duchemin2019,duchemin2021} we use, for large systems, grids that are optimized for every atom in its local environment; this optimization is only summarized here and will be described in detail in a separate work.\cite{TyagiPasquierWilhelm2026} 
Our study leads to three main results: i) for the GW100 and ACC24 sets, RI-RS $G_0W_0$ reproduces the HOMO and LUMO energies of the tensor-based low-scaling $GW$ algorithm in CP2K with maximum absolute errors of 1 and 6~meV, respectively, and those of the canonical $G_0W_0$ with contour deformation in FHI-aims with mean absolute errors below 10~meV; ii) for nanographenes with up to 9224 atoms, the cost of $G_0W_0$ grows as $L^{2.2}$ with the length $L$ for the largest systems; iii) the computation of the fitting coefficients scales almost linearly with system size, and the most expensive step for the largest systems is the computation of the screened interaction in the auxiliary basis, which requires the inversion of the dielectric matrix at each imaginary frequency.

The remainder of this article is organized as follows: In Sec.~\ref{sec:theory}, we summarize the RI-RS $G_0W_0$ algorithm and its implementation. Section~\ref{sec:compdetails} contains the computational details. In Sec.~\ref{sec:results}, we benchmark the numerical precision of RI-RS for molecules and nanographenes and analyze the computational scaling with system size.


\section{Theory and Implementation}
\label{sec:theory}

\subsection{Low-scaling $G_0W_0$ with the resolution of the identity}
\label{sec:theory_gw}

We start from a KS calculation with molecular orbitals (MOs) $\psi_n(\mathbf r)=\sum_\mu C_{\mu n}\phi_\mu(\mathbf r)$, expanded in Gaussian AOs $\phi_\mu$, and KS eigenvalues $\varepsilon_n$. The $G_0W_0$ quasiparticle energies are obtained from\cite{hedin1965new,Golze2019}
\begin{equation}
\varepsilon_n^{G_0W_0} = \varepsilon_n + \Sigma^\text{x}_{nn} + \text{Re}\,\Sigma^\text{c}_{nn}\big(\varepsilon_n^{G_0W_0}\big) - v^\text{xc}_{nn}\,,
\label{eq:qp}
\end{equation}
where $\Sigma^\text{x}_{nn}$, $\Sigma^\text{c}_{nn}$, and $v^\text{xc}_{nn}$ are the diagonal matrix elements of the exchange self-energy, the correlation self-energy, and the exchange--correlation potential in the KS orbital $\psi_n$.

The self-energy is the product of the Green's function $G$ and the screened Coulomb interaction $W$, which is obtained from the irreducible polarizability $\chi$. In the space--time method,\cite{rojas_1995,liu2016,wilhelm2018} these quantities are computed in imaginary time $i\tau$. We follow the convention of the original space--time method,\cite{rieger1999gw} in which the Green's function in the AO basis reads
\begin{equation}
G_{\mu\nu}(i\tau)=\begin{cases}
+i\sum\limits_{n}^\text{occ} C_{\mu n}\,C_{\nu n}\,e^{-|(\varepsilon_n-\varepsilon_\text{F})\tau|}\,, & \tau>0\,,\\[6pt]
-i\sum\limits_{n}^\text{vir} C_{\mu n}\,C_{\nu n}\,e^{-|(\varepsilon_n-\varepsilon_\text{F})\tau|}\,, & \tau<0\,,
\end{cases}
\label{eq:G}
\end{equation}
where $\varepsilon_\text{F}$ is a Fermi level in the HOMO--LUMO gap. The polarizability and the correlation self-energy are then products in real space,
\begin{align}
\chi(\mathbf r,\mathbf r',i\tau) &= -2\,G(\mathbf r,\mathbf r',i\tau)\,G(\mathbf r',\mathbf r,-i\tau)\,,
\label{eq:chi_r}\\
\Sigma^\text{c}(\mathbf r,\mathbf r',i\tau) &= i\,G(\mathbf r,\mathbf r',i\tau)\,W^\text{c}(\mathbf r,\mathbf r',i\tau)\,,
\label{eq:sigma_r}
\end{align}
where the factor 2 accounts for spin and $W^\text{c}$ is the correlation part of the screened interaction, i.e., $W$ without the bare Coulomb interaction. In Eq.~\eqref{eq:chi_r}, one of the two Green's functions is always occupied and the other one virtual, and the factors $\pm i$ cancel, such that $\chi$ is real. In Eq.~\eqref{eq:sigma_r}, $\Sigma^\text{c}$ contains the occupied states with a negative sign for $\tau>0$ and the virtual states with a positive sign for $\tau<0$. In contrast to the frequency-based $GW$ algorithm, Eq.~\eqref{eq:chi_r} does not require sums over pairs of occupied and virtual orbitals, which reduces the formal scaling of the polarizability from $O(N^4)$ to $O(N^3)$; exploiting the sparsity of the AO quantities reduces it further, as discussed below.

In the AO basis, $\chi$ and $\Sigma$ involve products of two AOs, $\phi_\mu(\mathbf r)\,\phi_\nu(\mathbf r)$, and the Coulomb interaction between such products leads to the four-center integrals
\begin{equation}
(\mu\nu|\lambda\sigma)=\int d\mathbf r\int d\mathbf r'\;\frac{\phi_\mu(\mathbf r)\,\phi_\nu(\mathbf r)\,\phi_\lambda(\mathbf r')\,\phi_\sigma(\mathbf r')}{|\mathbf r-\mathbf r'|}\,.
\label{eq:4c}
\end{equation}
Their number grows as $O(N^4)$, and they are therefore factorized with the RI,
\begin{equation}
(\mu\nu|\lambda\sigma) \approx \sum_{PQRS} (\mu\nu|P)\,M^{-1}_{PQ}\,V_{QR}\,M^{-1}_{RS}\,(S|\lambda\sigma)\,,
\label{eq:ri}
\end{equation}
where $P,Q,R,S$ denote auxiliary Gaussian functions $\varphi_P$ and $V_{PQ}$ is the Coulomb matrix of the auxiliary functions. The matrix $M_{PQ}$ and the three-center integrals $(\mu\nu|P)$ are the integrals of the RI metric $m(\mathbf r,\mathbf r')$,\cite{Vahtras1993,wilhelm2021}
\begin{align}
M_{PQ} &= \int d\mathbf r\int d\mathbf r'\;\varphi_P(\mathbf r)\,m(\mathbf r,\mathbf r')\,\varphi_Q(\mathbf r')\,,
\label{eq:M}\\
(\mu\nu|P) &= \int d\mathbf r\int d\mathbf r'\;\phi_\mu(\mathbf r)\,\phi_\nu(\mathbf r)\,m(\mathbf r,\mathbf r')\,\varphi_P(\mathbf r')\,.
\label{eq:3c_metric}
\end{align}
Equation~\eqref{eq:ri} becomes exact for a complete auxiliary basis, independently of the metric. Besides the Coulomb metric, $m(\mathbf r,\mathbf r')=1/|\mathbf r-\mathbf r'|$, and the overlap metric, $m(\mathbf r,\mathbf r')=\delta(\mathbf r-\mathbf r')$,\cite{Vahtras1993} several short-range metrics have been introduced that keep the three-center integrals sparse, for example the attenuated Coulomb metric based on the complementary error function.\cite{Jung2005,Reine2008,Luenser2017} Recently, a smoothed truncated Coulomb potential, in which the sharp truncation boundary is softened by a Gaussian convolution, has been introduced for Gaussian basis sets.\cite{Yang2026sTC} We use the truncated Coulomb metric,\cite{wilhelm2021} $m(\mathbf r,\mathbf r')=v_{r_\text{c}}(\mathbf r,\mathbf r')$ with
\begin{equation}
v_{r_\text{c}}(\mathbf r,\mathbf r') =
\begin{cases}
1/|\mathbf r-\mathbf r'| & \text{if } |\mathbf r-\mathbf r'|\leq r_\text{c}\,,\\
0 & \text{else}\,,
\end{cases}
\label{eq:vrc}
\end{equation}
where $r_\text{c}$ is the cutoff radius. With this metric, $(\mu\nu|P)$ vanishes if $\varphi_P$ is far from $\phi_\mu$ or $\phi_\nu$, while the accuracy is close to that of the Coulomb metric for $r_\text{c}$ of a few \AA.\cite{wilhelm2021}

With the RI, $\chi$ and $W$ are computed in the auxiliary basis. Inserting Eq.~\eqref{eq:G} into Eq.~\eqref{eq:chi_r} and using Eq.~\eqref{eq:ri}, the polarizability in the auxiliary basis reads\cite{wilhelm2021}
\begin{equation}
\chi_{PQ}(i\tau) = -2\sum_{\mu\nu\lambda\sigma} (\mu\nu|P)\,G_{\mu\lambda}(i\tau)\,G_{\sigma\nu}(-i\tau)\,(\lambda\sigma|Q)\,.
\label{eq:chi_ri}
\end{equation}
From $\chi$, we obtain the screened interaction: after a Fourier transform to imaginary frequency $i\omega$, the dielectric matrix and the correlation part of $W$ are
\begin{align}
\bm{\upepsilon}(i\omega) &= \mathbf{1} - \mathbf{V}^{1/2} \mathbf{M}^{-1}\,\bm{\upchi}(i\omega)\,\mathbf{M}^{-1} \mathbf{V}^{1/2}\,,
\label{eq:eps}\\
\mathbf{W}^\text{c}(i\omega) &= \mathbf{V}^{1/2}\big[\bm{\upepsilon}^{-1}(i\omega) - \mathbf{1}\big]\mathbf{V}^{1/2}\,.
\label{eq:W}
\end{align}
Their computation involves dense matrices of the size of the auxiliary basis and scales as $O(N^3)$. Bold symbols denote matrices in the auxiliary basis. $\mathbf{W}^\text{c}$ is transformed back to imaginary time and multiplied by the inverse metric from both sides, $\widetilde{\mathbf{W}}^\text{c}(i\tau)=\mathbf{M}^{-1}\mathbf{W}^\text{c}(i\tau)\mathbf{M}^{-1}$. Inserting $G$ and $\widetilde W^\text{c}$ into Eq.~\eqref{eq:sigma_r} gives the correlation self-energy in the AO basis,
\begin{equation}
\Sigma^\text{c}_{\lambda\sigma}(i\tau) = i\sum_{\mu\nu PQ} (\lambda\mu|P)\,G_{\mu\nu}(i\tau)\,\widetilde W^\text{c}_{PQ}(i\tau)\,(Q|\nu\sigma)\,.
\label{eq:sigma_ri}
\end{equation}
The exchange self-energy has the same form, with $-\gamma_{\mu\nu}$ in place of $iG_{\mu\nu}(i\tau)$, where $\gamma_{\mu\nu}=\sum_n^\text{occ}C_{\mu n}C_{\nu n}$ is the density matrix, i.e., $-iG_{\mu\nu}(i\tau)$ for $\tau\rightarrow0^+$, and the bare interaction $\widetilde{\mathbf{V}} = \mathbf{M}^{-1}\mathbf{V}\mathbf{M}^{-1}$ in place of $\widetilde W^\text{c}$. The matrix elements in Eq.~\eqref{eq:qp} follow from the transformation to the MO basis, $\Sigma_{nn}=\sum_{\mu\nu}C_{\mu n}\,\Sigma_{\mu\nu}\,C_{\nu n}$, and the dependence of $\Sigma^\text{c}_{nn}$ on real frequency from analytic continuation (Sec.~\ref{sec:theory_grid_gw}).

In the tensor-based low-scaling algorithm,\cite{wilhelm2021,Graml2024} Eqs.~\eqref{eq:chi_ri} and \eqref{eq:sigma_ri} are evaluated as contractions of the sparse three-center tensor $(\mu\nu|P)$ with $G$ and $\widetilde W^\text{c}$. In these contractions, the two AO indices $\mu$ and $\nu$ of the integral are coupled to each other and to the auxiliary index $P$, and the number of non-zero elements per atom grows quickly with the size and diffuseness of the basis sets.

\subsection{Real-space resolution of the identity}
\label{sec:theory_rirs}

The idea of RI-RS becomes transparent when the three-center integral is written as a single real-space integral,\cite{duchemin2019,Delesma2024}
\begin{align}
(\mu\nu|P) &= \int d\mathbf r\; \phi_\mu(\mathbf r)\,\phi_\nu(\mathbf r)\,v_P(\mathbf r)\,,
\label{eq:3c_int}\\
v_P(\mathbf r) &= \int d\mathbf r'\; v_{r_\text{c}}(\mathbf r,\mathbf r')\,\varphi_P(\mathbf r')\,,
\label{eq:vP}
\end{align}
where $v_P(\mathbf r)$ is the potential generated by the auxiliary function $\varphi_P$ in the truncated Coulomb metric, Eq.~\eqref{eq:vrc}. 
Because of the truncation and the Gaussian decay of $\varphi_P$, $v_P(\mathbf r)$ is negligible outside a sphere of radius $r_\text{c}+r_\text{RI}(A)$ around the atom $A$ of $\varphi_P$, where $r_\text{RI}(A)=\sqrt{-\ln\epsilon\,/\,\alpha^\text{RI}_\text{min}(A)}$ is the radius of the most diffuse auxiliary function on this atom, $\alpha^\text{RI}_\text{min}(A)$ is its Gaussian exponent, and $\epsilon$ is the filter threshold. We approximate $v_P(\mathbf r)$ by zero outside this sphere. If the integral in Eq.~\eqref{eq:3c_int} were evaluated by numerical quadrature on a set of real-space grid points $\{\mathbf r_l\}$ with weights $w_l$, it would read $\sum_l w_l\,\phi_\mu(\mathbf r_l)\,\phi_\nu(\mathbf r_l)\,v_P(\mathbf r_l)$. This form motivates the working expression of RI-RS,\cite{Parrish2013,duchemin2019,duchemin2021,Delesma2024}
\begin{align}
(\mu\nu|P)_\text{RI-RS} 
= \sum_{l} \phi_\mu(\mathbf r_l)\,\phi_\nu(\mathbf r_l)\,Z_{lP}\,,
\label{eq:rirs}
\end{align}
in which the product $w_l\,v_P(\mathbf r_l)$ is replaced by the coefficients $Z_{lP}$. In RI-RS, neither the potential $v_P(\mathbf r_l)$ nor quadrature weights are computed; instead, $Z_{lP}$ is fitted directly to the three-center integrals, as described below.
In contrast to the RI of Eq.~\eqref{eq:ri}, in which the product of two AOs is expanded in auxiliary functions, the grid representation in Eq.~\eqref{eq:rirs} factorizes this product into the separate AO values $\phi_\mu(\mathbf r_l)$ and $\phi_\nu(\mathbf r_l)$, such that the two AO indices are decoupled. Each factor is local: $\phi_\mu(\mathbf r_l)$ is negligible if $\mathbf r_l$ is far from the atom of $\phi_\mu$, and, since $Z_{lP}$ replaces $w_l\,v_P(\mathbf r_l)$, we set $Z_{lP}=0$ if $\mathbf r_l$ lies outside the sphere of atom $A$. The grid is the union of atom-centered grids, $\{\mathbf r_l\}=\bigcup_A\{\mathbf R_A+\mathbf r^{A}_l\}$, so that the number of grid points grows linearly with the number of atoms.

Following Duchemin and Blase,\cite{duchemin2019} we determine $Z_{lP}$ by a least-squares fit of Eq.~\eqref{eq:rirs} to the three-center integrals in the truncated Coulomb metric,
\begin{align}
    Z_{lP}= \underset{Z_{lP}}{\text{argmin}}\sum_{\mu\nu}\Big[(\mu\nu|P)_\text{RI-RS} -(\mu\nu|P) \Big]^2\,.
\end{align}
Consistent with the locality of $v_P$, we restrict the optimization of $Z_{lP}$ for auxiliary functions $P$ on atom $A$ to grid points $\mathbf r_l$ and $\mathbf r_{l'}$ within a sphere of radius $r_\text{c}+r_\text{RI}(A)$ around $A$. The fit then decouples into independent linear systems, one for every atom $A$,
\begin{equation}
\sum_{l'} D_{ll'}\,Z_{l'P} = d_{lP}\,,
\label{eq:fit}
\end{equation}
with
\begin{align}
D_{ll'} &= \Big[\sum_\mu \phi_\mu(\mathbf r_l)\,\phi_\mu(\mathbf r_{l'})\Big]^2\,,
\label{eq:Dd}\\
d_{lP} &= \sum_{\mu\nu}\phi_\mu(\mathbf r_l)\,\phi_\nu(\mathbf r_l)\,(\mu\nu|P)\,,
\label{eq:dlP}
\end{align}
where $l,l'$ run over the grid points in the sphere of atom $A$ and $P$ over the auxiliary functions of $A$. The matrix $D$ is ill-conditioned because nearby grid points give almost linearly dependent rows. We therefore scale $D$ to unit diagonal and add a Tikhonov regularization,\cite{duchemin2019}
\begin{equation}
D'_{ll'} = \frac{D_{ll'}}{\sqrt{D_{ll}\,D_{l'l'}}} + \lambda\,\delta_{ll'}\,,
\label{eq:tikhonov}
\end{equation}
solve the scaled system by Cholesky decomposition, and undo the scaling. The size of every linear system is set by the number of grid points within one sphere, which does not depend on the system size, such that the computation of all $Z_{lP}$ scales linearly with the number of atoms. Since $Z_{lP}$ is fitted to the integrals in the truncated Coulomb metric, RI-RS approximates the tensor-based algorithm of Sec.~\ref{sec:theory_gw} and does not change the RI metric, the auxiliary basis, or Eqs.~\eqref{eq:eps} and \eqref{eq:W}.

\subsection{Real-space grids}
\label{sec:theory_grid}

We use the atom-centered grids of Duchemin and Blase,\cite{duchemin2019,duchemin2021} which have been optimized for every element up to Kr (fourth row of the periodic table) to reproduce the three-center integrals of isolated atoms with the def2-TZVP basis set. They contain about five times more points than the corresponding auxiliary basis set has functions. For large systems, we instead construct a smaller grid that is optimized for the system at hand in local atomic environments; details will be given in a separate work.\cite{TyagiPasquierWilhelm2026} For every atom $A$, we define the cluster $C_A$ of all atoms within a radius $R_\text{RS}$ around $A$,
\begin{equation}
C_A = \{B:\,|\mathbf R_B-\mathbf R_A|<R_\text{RS}\}\,,
\label{eq:cluster}
\end{equation}
and the normalized RI-RS error of this cluster and its average over all $N$ atoms,
\begin{align}
E_A &= \frac{\sum\limits_{\substack{\mu\nu\in C_A\\P\in A}}\!\Big[(\mu\nu|P) - \!\sum\limits_{l\in G_A}\!\phi_\mu(\mathbf r_l)\phi_\nu(\mathbf r_l)Z^{(A)}_{lP}\Big]^2}{\sum\limits_{\substack{\mu\nu\in C_A\\P\in A}}(\mu\nu|P)^2}\,,
\label{eq:gridopt}\\
E_\text{loc} &= \frac{1}{N}\sum_{A} E_A\,,
\label{eq:Eloc}
\end{align}
where the AOs $\phi_\mu$ and $\phi_\nu$ are centered on the atoms in $C_A$, the auxiliary functions $\varphi_P$ on the central atom $A$, $G_A$ is the set of grid points of all atoms in $C_A$, and the coefficients $Z^{(A)}_{lP}$ are obtained from Eq.~\eqref{eq:fit} for the cluster only. The clusters overlap, such that the grid of an atom enters the fits of all neighboring environments, including three-center integrals in which $\phi_\mu$, $\phi_\nu$, and $\varphi_P$ are centered on different atoms. The grid coordinates of all atoms are optimized together by minimizing $E_\text{loc}$ with the limited-memory Broyden--Fletcher--Goldfarb--Shanno method with bound constraints (L-BFGS-B)\cite{Byrd1995,Zhu1997} using analytic gradients with respect to the grid coordinates. A similar optimization of grid points has been used for least-squares THC.\cite{Parrish2013DVR} The starting grid of atom $A$ is a radial Lebedev grid\cite{LEBEDEV197544} with $30\,N_\text{AO}^A$ points, where $N_\text{AO}^A$ is the number of AOs of $A$, from which a fixed number of points per AO is selected by a pivoted Cholesky decomposition of the matrix $D_{ll'}$ of Eq.~\eqref{eq:Dd} restricted to $C_A$. After the optimization, $Z_{lP}$ is recomputed for the entire system. Since $R_\text{RS}$ and the maximum number of optimization steps (Sec.~S1 of the Supporting Information, SI) do not depend on the system size, the cost of the grid optimization grows linearly with the number of atoms, and the optimized grid adapts to the chemical environment of every atom and to the basis set in use.

\subsection{$G_0W_0$ in the grid representation}
\label{sec:theory_grid_gw}

\begin{figure}[t]
\centering
\includegraphics[width=0.95\linewidth]{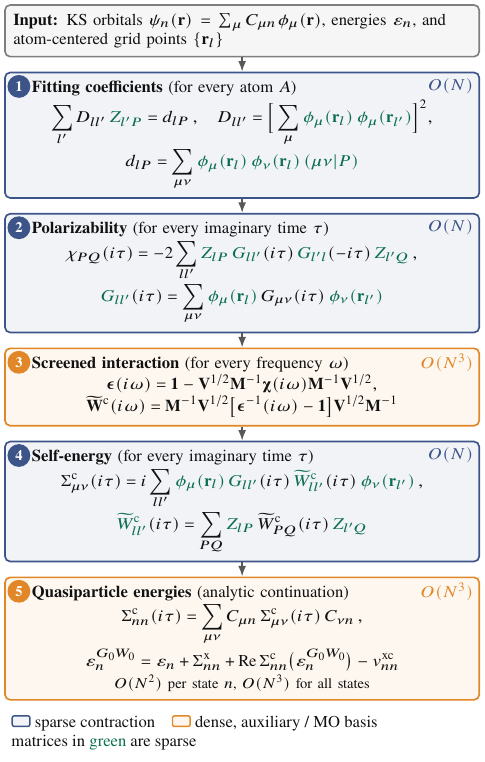}
\caption{Workflow of the RI-RS $G_0W_0$ space--time algorithm. The label in the top-right corner of each box gives the formal scaling of the step with the number of atoms $N$ for large systems, in which the AO cutoff, the truncated Coulomb metric, and the cutoff on the Green's function at the grid points make all grid matrices sparse. Bold symbols denote matrices in the auxiliary (RI) basis. Matrices shown in green are sparse for large systems, so that the contractions in steps 1, 2, and 4 involve only $O(N)$ non-zero elements. Steps 3 and 5 are dense: the inversion of the dielectric matrix and the multiplication by $\mathbf{M}^{-1}$ in the auxiliary basis, and the transformation of the self-energy to the MO basis, which costs $O(N^2)$ per state and $O(N^3)$ for all states. The AO Green's function $G_{\mu\nu}(i\tau)$ that enters steps 2 and 4 is computed from the MO coefficients by dense matrix multiplication, which scales as $O(N^3)$.}
\label{fig:workflow}
\end{figure}

In previous implementations of RI-RS, Eq.~\eqref{eq:rirs} is used to construct the three-center quantity, and its locality is lost at a later stage. Delesma \textit{et al.}\cite{Delesma2024} compute the three-center quantity in the AO basis and transform it to the MO basis, $(nm|P)=\sum_{\mu\nu}C_{\mu n}C_{\nu m}(\mu\nu|P)$, which then replaces the corresponding RI-V quantity in the conventional expressions of RPA and $GW$. In the space--time approach of Duchemin and Blase,\cite{duchemin2019,duchemin2021} the Green's function on the grid is built from the MOs, i.e., Eq.~\eqref{eq:G} with $C_{\mu n}C_{\nu n}$ replaced by $\psi_n(\mathbf r_l)\,\psi_n(\mathbf r_{l'})$, where $\psi_n(\mathbf r_l)=\sum_\mu C_{\mu n}\phi_\mu(\mathbf r_l)$, and the screened interaction and the self-energy are computed with dense matrix algebra. In both cases, the delocalized MOs make all quantities dense: the number of elements $(nm|P)$ grows as $O(N^3)$, and the space--time construction of the polarizability scales as $O(N^3)$ independently of the shape of the system.\cite{duchemin2021} Here, we never transform to the MO basis before the final quasiparticle step and evaluate both the polarizability and the self-energy in the grid representation with the local matrices $\phi_\mu(\mathbf r_l)$ and $Z_{lP}$ and the AO Green's function, so that the locality of all quantities can be exploited. Inserting Eq.~\eqref{eq:rirs} into Eq.~\eqref{eq:chi_ri}, the sums over $\mu,\nu,\lambda,\sigma$ can be carried out separately for every pair of grid points,\cite{duchemin2021}
\begin{equation}
\chi_{PQ}(i\tau) = -2\sum_{ll'} Z_{lP}\,G_{ll'}(i\tau)\,G_{l'l}(-i\tau)\,Z_{l'Q}\,,
\label{eq:chi_rs}
\end{equation}
where
\begin{equation}G_{ll'}(i\tau) = \sum_{\mu\nu}\phi_\mu(\mathbf r_l)\,G_{\mu\nu}(i\tau)\,\phi_\nu(\mathbf r_{l'})
\label{eq:G_rs}
\end{equation}
is the Green's function at the grid points. The product $\chi_{ll'}(i\tau)=-2\,G_{ll'}(i\tau)G_{l'l}(-i\tau)$, the polarizability at the grid points, is taken element by element. In the same way, Eq.~\eqref{eq:sigma_ri} becomes
\begin{equation}
\Sigma^\text{c}_{\lambda\sigma}(i\tau) = i\sum_{ll'}\phi_\lambda(\mathbf r_l)\,G_{ll'}(i\tau)\,\widetilde W^\text{c}_{ll'}(i\tau)\,\phi_\sigma(\mathbf r_{l'})\,,
\label{eq:sigma_rs}
\end{equation}
with the screened interaction at the grid points
\begin{equation}
\widetilde W^\text{c}_{ll'}(i\tau) = \sum_{PQ} Z_{lP}\,\widetilde W^\text{c}_{PQ}(i\tau)\,Z_{l'Q}\,,
\label{eq:W_rs}
\end{equation}and the exchange self-energy follows from Eq.~\eqref{eq:sigma_rs} by replacing $iG_{ll'}(i\tau)$ with $-\gamma_{ll'}$ and $\widetilde W^\text{c}_{ll'}$ with $\widetilde V_{ll'}$, where $\gamma_{ll'}=\sum_{\mu\nu}\phi_\mu(\mathbf r_l)\,\gamma_{\mu\nu}\,\phi_\nu(\mathbf r_{l'})$ is the density matrix at the grid points and $\widetilde V_{ll'}=\sum_{PQ}Z_{lP}\,\widetilde V_{PQ}\,Z_{l'Q}$. Equations~\eqref{eq:chi_rs}--\eqref{eq:W_rs} are the real-space form of the space--time method:\cite{rojas_1995} $\chi$ and $\Sigma$ are products of two functions of $\mathbf r_l$ and $\mathbf r_{l'}$, evaluated on a small, atom-centered grid instead of an equidistant one. The full workflow is summarized in Figure~\ref{fig:workflow}.

All steps in Eqs.~\eqref{eq:chi_rs}--\eqref{eq:W_rs} are matrix products with the matrices $\phi_\mu(\mathbf r_l)$ and $Z_{lP}$, followed by a Hadamard product. The grid-by-grid matrices $G_{ll'}$, $\chi_{ll'}$, and $\widetilde W^\text{c}_{ll'}$ are never stored completely; they are computed in batches of grid points and contracted immediately. We store all matrices with a grid index in the distributed block-compressed sparse row (DBCSR) format\cite{Borstnik2014} and discard blocks below the filter threshold $\epsilon$. DBCSR has been developed for linear-scaling density functional theory (DFT)\cite{VandeVondele2012} and is also the basis of the low-scaling RPA and $GW$ implementations in CP2K.\cite{WilhelmRPA2016,wilhelm2018,wilhelm2021} 

For large systems, the following three properties make these matrices sparse:

First, the AOs decay as Gaussians, such that $\phi_\mu(\mathbf r_l)$ is negligible if $\mathbf r_l$ is far from the center of $\phi_\mu$. We therefore evaluate the AOs on the grid only within a radius $r_\text{AO}$ around their atom $A_\mu$,
\begin{align}
\phi_\mu(\mathbf r_l) &\rightarrow
\begin{cases}
\phi_\mu(\mathbf r_l) & \text{if } |\mathbf r_l-\mathbf R_{A_\mu}| \leq r_\text{AO}(A_\mu)\,,\\[2pt]
0 & \text{otherwise}\,,
\end{cases}
\label{eq:rao_cut}\\[4pt]
r_\text{AO}(A) &= \sqrt{-\ln\epsilon\,/\,\alpha_\text{min}(A)}\,,
\label{eq:rao}
\end{align}
where $\alpha_\text{min}(A)$ is the smallest Gaussian exponent of the AOs on atom $A$, i.e., $r_\text{AO}(A)$ is the distance at which the most diffuse Gaussian of the atom has decayed to $\epsilon$. Alternatively, $r_\text{AO}$ can be set to a fixed value for all atoms, as done for the size scaling of the nanographenes in this work. 

Second, $Z_{lP}$ is non-zero only within the sphere of the atom of $\varphi_P$ because of the truncated Coulomb metric (Sec.~\ref{sec:theory_rirs}). The number of non-zero elements of both matrices thus grows linearly with system size. 

Third, the Green's function decays exponentially with distance in systems with a gap,\cite{Kohn1996,Prodan2005} and we neglect $G_{ll'}$ and $\gamma_{ll'}$ for pairs of grid blocks (the grid points of one atom, in batches of up to 32) whose centers are farther apart than $r_W$. The cutoff $r_W$ is a numerical parameter that is not fixed by the method and is chosen from convergence tests (Sec.~\ref{sec:convergence}). Since $\widetilde W^\text{c}_{ll'}$ and $\widetilde V_{ll'}$ enter Eq.~\eqref{eq:sigma_rs} only through the element-by-element product with $G_{ll'}$ or $\gamma_{ll'}$, they are needed only for the pairs of grid points for which this factor is non-zero, although the screened interaction itself is long-ranged. 
The cutoff $r_W$ therefore primarily reduces the memory needed for the grid-by-grid matrices, which would otherwise be dense because of the long range of $\widetilde W^\text{c}_{ll'}$, and to a lesser extent the computation time. 

With these three properties, the number of non-zero elements of all matrices in Eqs.~\eqref{eq:chi_rs}--\eqref{eq:W_rs} grows linearly with system size, and the contractions for $\chi$, $\Sigma^\text{x}$, and $\Sigma^\text{c}$ scale as $O(N)$. Three kinds of $O(N^3)$ steps remain. First, the AO Green's function $G_{\mu\nu}(i\tau)$ of Eq.~\eqref{eq:G} is computed from the MO coefficients by a dense matrix multiplication for every time point, before it is filtered and stored as a sparse matrix. Second, the operations in the auxiliary basis, Eqs.~\eqref{eq:eps} and \eqref{eq:W}, and the multiplications by $\mathbf{M}^{-1}$ are dense. Third, the quasiparticle step diagonalizes the KS matrix and transforms the full self-energy matrix to the MO basis instead of only the diagonal elements of the states of interest that enter Eq.~\eqref{eq:qp}.

The correlation self-energy $\Sigma^\text{c}_{nn}(i\tau)$ is transformed to imaginary frequency and analytically continued to the real frequency axis with a Pad\'e model,\cite{Vidberg1977,wilhelm2021} and Eq.~\eqref{eq:qp} is solved by Newton's method. Optionally, a state-specific Hedin shift\cite{li2022benchmark,Pasquier2026} is applied; we denote $G_0W_0$ with the Hedin shift as $G_0W_0$+H. The Hedin shift mimics eigenvalue self-consistency in $G$ at the cost of $G_0W_0$ and reduces numerical instabilities due to poles of the self-energy close to the quasiparticle energy, which can occur for a PBE starting point.\cite{Schambeck2024,Pasquier2026}


\begin{figure*}
\centering
\includegraphics[width=\linewidth]{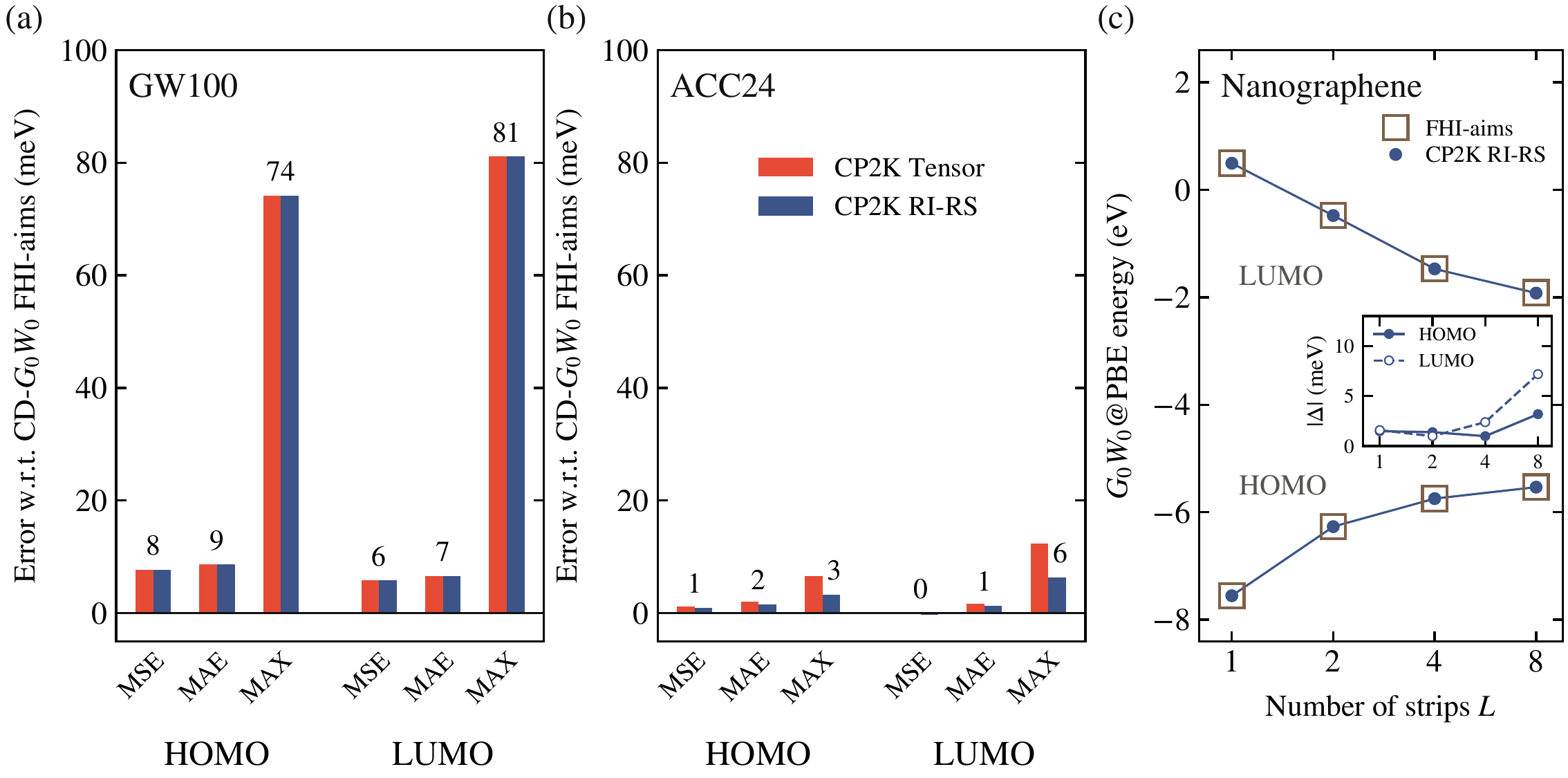}
\caption{Benchmark of RI-RS $G_0W_0$. (a, b) Mean signed (MSE), mean absolute (MAE), and maximum absolute (MAX) error of the HOMO and LUMO quasiparticle energies with respect to CD-$G_0W_0$ in FHI-aims for (a) the GW100 set and (b) the ACC24 set ($G_0W_0$@PBE0, def2-TZVP). Shown are the tensor-based low-scaling $GW$ algorithm in CP2K (red) and RI-RS (blue); the numbers are the RI-RS values. (c) HOMO and LUMO quasiparticle energies of nanographenes with $L=1,2,4,8$ strips from FHI-aims and RI-RS ($G_0W_0$@PBE, def2-TZVP); the inset shows the absolute error $|\Delta|$ of RI-RS with respect to FHI-aims.}
\label{fig:validation}
\end{figure*}

\section{Computational Details}
\label{sec:compdetails}

We have implemented the RI-RS $G_0W_0$ algorithm in the CP2K package\cite{Iannuzzi2026,Wilhelm2026CP2K} (development version 2026.2). All calculations are all-electron calculations for non-periodic systems within the Gaussian and augmented plane-wave (GAPW) scheme.\cite{Lippert1999} The RI-RS calculations for GW100, ACC24, and the nanographenes with up to 584 atoms (80 atoms for aug-cc-pVDZ) are compared with the tensor-based low-scaling $GW$ algorithm in CP2K\cite{wilhelm2021,Graml2024} with the same DFT starting point, orbital basis, auxiliary basis, and RI employing the truncated Coulomb metric. Both algorithms use 30 minimax time and frequency points,\cite{kaltak2014low,liu2016,wilhelm2021,Azizi2024} a filter threshold of $\epsilon=10^{-10}$ (atomic units), and analytic continuation of the correlation self-energy with a Pad\'e model.\cite{Vidberg1977,wilhelm2021} In RI-RS, we use the atom-centered grids of Duchemin and Blase optimized for the def2-TZVP basis set\cite{duchemin2021} and a Tikhonov parameter of $\lambda=10^{-8}$. For the size scaling of nanographenes, we additionally apply the cutoffs $r_\text{AO}=6$~\AA\ and $r_W=30$~\AA\ and optimize grids with six grid points per AO, which we refer to as RI-RS-Opt. The RI-RS-Opt calculations were carried out with a later revision of CP2K with a more efficient grid optimization and faster dense steps (Sec.~S1 of the SI). Reference calculations were carried out with FHI-aims\cite{Blum2009,ren2012} using the same orbital basis sets and DFT starting points, and the global RI with the Coulomb metric. For GW100 and ACC24, FHI-aims uses the contour-deformation (CD) technique,\cite{Golze2018} and for all nanographenes analytic continuation with a Pad\'e model.

We study the GW100\cite{gw100} and ACC24\cite{Richard2016,Knight2016} sets at the $G_0W_0$@PBE0\cite{Perdew1996,Adamo1999} level with the def2-TZVP basis set,\cite{Weigend2005,Weigend1998} restricting the GW100 set to the 93 molecules that contain only elements up to Kr, for which real-space grids are available.\cite{duchemin2021} In addition, we study the nanographenes C$_{14L}$H$_{4L+8}$ of Ref.~\onlinecite{Pasquier2026} with $L=1,2,4,\ldots,512$ strips (26 to 9224 atoms). For $L\leq8$, we compare $G_0W_0$@PBE with FHI-aims using the def2-TZVP and aug-cc-pVDZ\cite{Dunning1989,ccpvtzbasis} basis sets; for the size scaling, we compute $G_0W_0$@PBE with the Hedin shift\cite{li2022benchmark,Pasquier2026} ($G_0W_0$+H@PBE) with the aug-SZV-MOLOPT-ae-mini basis set\cite{Pasquier2026} for all $L$ and with aug-cc-pVDZ for $L\leq16$. All timings were obtained on the Noctua~2 cluster (AMD EPYC 7763 processors, 128 cores per node) and are reported in core hours, i.e., wall time multiplied by the number of cores. Errors with respect to a reference are given as mean signed error (MSE), mean absolute error (MAE), and maximum absolute error (MAX). Further computational details are given in Sec.~S1 of the SI.


\section{Results and Discussion}
\label{sec:results}

\subsection{Benchmarking for molecules and nanographenes}
\label{sec:precision}

We first assess the accuracy of RI-RS for the GW100 and ACC24 benchmark sets, see Figure~\ref{fig:validation}a,b. For GW100, RI-RS yields an MAE of 9~meV for the HOMO and 7~meV for the LUMO with respect to FHI-aims CD-$G_0W_0$, with MSEs of 8 and 6~meV. The tensor-based low-scaling algorithm in CP2K gives the same statistics: for every molecule of GW100, the HOMO and LUMO energies from RI-RS have a maximum absolute error of 1~meV with respect to the tensor-based algorithm, which is the precision with which CP2K prints the quasiparticle energies. For GW100, the real-space factorization of the three-center integrals therefore adds no measurable error to the RI with the truncated Coulomb metric that it is fitted to. Both for the HOMO and for the LUMO, RI-RS agrees with FHI-aims within 10~meV for 78 of the 93 molecules. All errors larger than 20~meV, except for the HOMO of NaCl, occur for molecules containing fourth-row elements (K to Kr), with the largest errors of 74~meV for the HOMO of Cu$_2$ and 81~meV for the LUMO of Br$_2$. Since the tensor-based algorithm shows the same errors, they originate from differences between the two codes, for example in the all-electron treatment of the heavier elements, in the auxiliary basis sets and RI metrics, or in the analytic continuation in CP2K compared to the contour deformation in FHI-aims, and not from RI-RS. For the ACC24 set of organic acceptor molecules, the agreement is even better, with MAEs of 2 and 1~meV and maximum absolute errors of 3 and 6~meV for HOMO and LUMO, respectively. Here, the error of RI-RS with respect to the tensor-based algorithm is at most 1~meV for 21 of the 24 molecules and at most 6~meV for all of them.

Figure~\ref{fig:validation}c compares the $G_0W_0$@PBE HOMO and LUMO energies of the nanographenes with $L=1$ to 8 (26 to 152 atoms) from RI-RS and FHI-aims with the def2-TZVP basis set. These systems are larger and more extended than the molecules in GW100 and ACC24, and they are the systems for which we analyze the computational scaling below. RI-RS reproduces FHI-aims with a maximum absolute error of 7~meV, for the LUMO of $L=8$, and the HOMO--LUMO gaps agree within 4~meV. A similar agreement is found with the aug-cc-pVDZ basis set (maximum absolute error of 9~meV for the HOMO and LUMO energies and of 10~meV for the HOMO--LUMO gaps) and with the Hedin shift (HOMO--LUMO gaps within 8~meV for $L=1$ to 8), see Tables~S1--S3 in the SI. Note that the real-space grids were optimized by Duchemin and Blase for the def2-TZVP basis set;\cite{duchemin2021} the agreement with aug-cc-pVDZ shows that they transfer to other basis sets, including diffuse augmented basis sets that are needed for converged unoccupied states.

\begin{figure}[t]
\centering
\includegraphics[width=\linewidth]{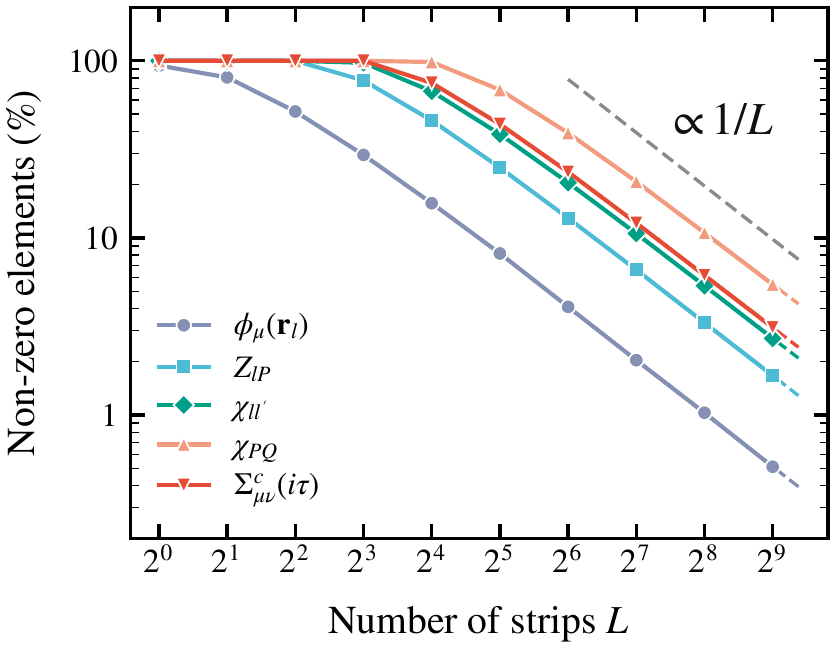}
\caption{Fraction of non-zero elements of the grid matrices $\phi_\mu(\mathbf r_l)$, $Z_{lP}$, and $\chi_{ll'}$ (which shares its sparsity pattern with $G_{ll'}$ and $\widetilde W^\text{c}_{ll'}$), of the auxiliary-basis matrix $\chi_{PQ}$, and of the correlation self-energy $\Sigma^\text{c}_{\mu\nu}(i\tau)$ in the AO basis (first time point) for the nanographenes with $L$ strips (RI-RS-Opt, aug-SZV-MOLOPT-ae-mini). The matrices are stored in blocks (grid points of one atom, in batches of up to 32, times the AOs or auxiliary functions of one atom), and a block is discarded if its norm is below the filter threshold $\epsilon=10^{-10}$; the fraction of non-zero elements counts all elements of the stored blocks. Dashed lines are power-law fits to the three largest systems; all five follow $1/L$ (gray line), i.e., the number of non-zero elements grows linearly with $L$.}
\label{fig:sparsity}
\end{figure}

\subsection{Convergence of the numerical parameters}
\label{sec:convergence}

The fit of $Z_{lP}$ is regularized with the Tikhonov parameter $\lambda$, as shown in Eq.~\eqref{eq:tikhonov}. Figure~S1 shows the errors with respect to FHI-aims for the ACC24 set for $\lambda$ between 0 and $10^{-2}$. For all $\lambda\leq10^{-4}$, including the fit without regularization, the MAE is at most 2~meV for the HOMO and 1~meV for the LUMO, and the quasiparticle energies change by at most 2~meV (HOMO) and 5~meV (LUMO). Only the large value $\lambda=10^{-2}$ shifts HOMO and LUMO systematically upward by 13 and 12~meV on average. The quasiparticle energies are thus insensitive to $\lambda$ over six orders of magnitude, and we keep $\lambda=10^{-8}$. For comparison, Duchemin and Blase used $\lambda=4\times10^{-7}$ with a similar normalization of $D$,\cite{duchemin2019} and Delesma \textit{et al.} found their fit to be stable without regularization.\cite{Delesma2024}

For large systems, RI-RS uses three additional parameters to increase sparsity: the AO cutoff $r_\text{AO}$, the cutoff $r_W$ on the Green's function at the grid points (Sec.~\ref{sec:theory_grid_gw}), and the number of grid points per AO; the grid optimization depends in addition on the cluster radius $R_\text{RS}$ in Eq.~\eqref{eq:cluster}. Figure~S2 shows their effect on the $G_0W_0$+H@PBE HOMO--LUMO gap of the nanographene with $L=16$ (296 atoms, 69~\AA\ long). Increasing $r_\text{AO}$ from 6 to 7~\AA\ changes the gap by 2~meV, whereas $r_\text{AO}=5$~\AA\ lowers it by 55~meV, and the gap is converged within 4~meV for $r_W\geq25$~\AA. With six grid points per AO, the gap differs by 2~meV from the one with eight points per AO and by 5~meV from RI-RS without cutoffs on the full tabulated grid (4.129 versus 4.134~eV); together with the cutoffs, the optimized grid reduces the $G_0W_0$ cost by a factor of 22 compared to this reference (Sec.~\ref{sec:size}). With five and four points per AO, the gap changes by 9 and 17~meV. A cluster radius of 3~\AA\ changes the gap by 4~meV compared to 4~\AA\ at less than half of the cost of the grid optimization, whereas 2~\AA\ lowers the gap by 16~meV. With $\epsilon=10^{-10}$, the gap differs by 1~meV from $\epsilon=10^{-12}$ and by 2~meV from $\epsilon=10^{-8}$, whereas $\epsilon=10^{-6}$ shifts the gap by 25~meV. For the cutoff radius $r_\text{c}$ of the truncated Coulomb metric, the gap changes by 6~meV from $r_\text{c}=14$ to 16~\AA, and by 14~meV from 12 to 14~\AA. For $L=16$, all parameters used for the nanographenes are thus converged within 10~meV.

Figure~\ref{fig:sparsity} shows the resulting sparsity of the grid quantities for RI-RS-Opt. For the smallest nanographenes, all matrices are essentially dense. From $L=32$ onward, the fraction of non-zero elements of $\phi_\mu(\mathbf r_l)$, $Z_{lP}$, and $\chi_{ll'}$ decreases approximately as $1/L$, i.e., the number of non-zero elements grows only linearly with system size; for $L=512$, only 0.5\%, 1.7\%, and 2.7\% of the elements are non-zero. The auxiliary-basis polarizability $\chi_{PQ}$ shows the same $1/L$ behavior but is less sparse (5.5\% for $L=512$) than the grid quantities, because the auxiliary functions extend further than the AOs. The correlation self-energy in the AO basis, $\Sigma^\text{c}_{\mu\nu}(i\tau)$, also follows $1/L$ (3.1\% for $L=512$). With the tabulated grids, the number of grid points is 35 times the number of AOs (2.7 million points for $L=512$); the optimized grids reduce it to 6 times the number of AOs (0.46 million points).

\subsection{Scaling with system size}
\label{sec:size}

\begin{figure}[!tbp]
\centering
\includegraphics[width=\linewidth]{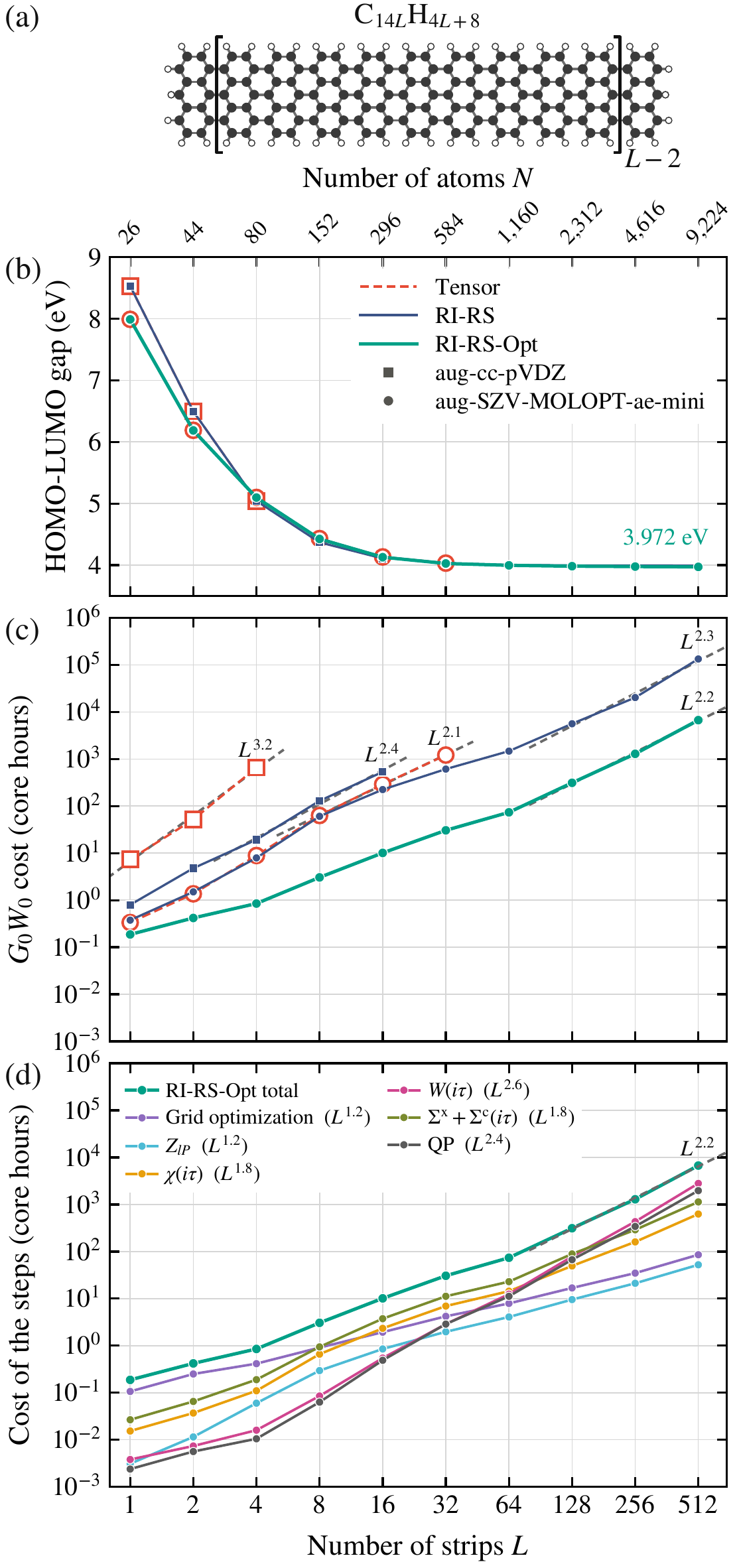}
\caption{$G_0W_0$+H@PBE on nanographenes C$_{14L}$H$_{4L+8}$ ($L=1$ to 512, $N=26$ to 9224 atoms). (a) Structure of the nanographene. (b) HOMO--LUMO gap; RI-RS and the tensor-based algorithm agree within 1~meV for all sizes computed with both. (c) $G_0W_0$ cost (without DFT) of the tensor-based algorithm (red, open symbols) and RI-RS (blue) with aug-cc-pVDZ (squares) and aug-SZV-MOLOPT-ae-mini (circles), and of RI-RS-Opt (green). (d) Cost of the steps of RI-RS-Opt (Figure~\ref{fig:workflow}). Gray dashed lines: power-law fits to the three largest systems.}
\label{fig:size}
\end{figure}

We now turn to the computational scaling of RI-RS. Figure~\ref{fig:size}b shows the $G_0W_0$+H@PBE HOMO--LUMO gap of the nanographenes as a function of the number of atoms. With RI-RS-Opt and the aug-SZV-MOLOPT-ae-mini basis set, the gap decreases from 7.989~eV for $L=1$ to 3.972~eV for $L=512$. Between $L=128$ and 512, the gap changes by 3~meV without cutoffs and by 11~meV with RI-RS-Opt. For every size computed with both algorithms ($L\leq32$; $L\leq4$ with aug-cc-pVDZ), RI-RS reproduces the gap of the tensor-based algorithm within the printed precision of 1~meV. The deviation of RI-RS-Opt from RI-RS without cutoffs and grid optimization is at most 22~meV. With aug-cc-pVDZ, the gap of $L=1$ is 0.54~eV larger than with aug-SZV-MOLOPT-ae-mini, while for $L=4$, 8, and 16 the two basis sets agree within 61~meV (25~meV for $L=16$), in line with the basis-set convergence reported in Ref.~\onlinecite{Pasquier2026}.

Figure~\ref{fig:size}c compares the cost of the five setups, with scaling exponents fitted to the three largest systems of every setup. Since the number of atoms is $N=18L+8$, an exponent in $L$ equals the exponent in $N$ for long nanographenes. The tensor-based algorithm with the aug-cc-pVDZ basis set was applied up to $L=4$ (80 atoms), for which it requires 661 core hours; for these short nanographenes ($L=1$ to 4), its cost grows as $L^{3.2}$, which corresponds to $N^{4.0}$. RI-RS requires 19 core hours for the same calculation, which is a speed-up of 34. With aug-cc-pVDZ, RI-RS scales as $L^{2.4}$ and reaches $L=16$ (296 atoms, 5800 AOs, and 17\,784 auxiliary functions). The smaller aug-SZV-MOLOPT-ae-mini basis set reduces the cost of both algorithms. Here, the tensor-based algorithm scales as $L^{2.1}$ for the largest nanographenes it was applied to ($L=8$ to 32). RI-RS without cutoffs scales as $L^{2.3}$ and is two times faster for $L=32$ (584 atoms). RI-RS-Opt scales as $L^{2.2}$ for the three largest nanographenes ($L=128$ to 512), where the dense steps become dominant. This setup is faster than RI-RS without cutoffs and than the tensor-based algorithm for all nanographenes, and 40 times faster than the latter for $L=32$. For $L=512$ (9224 atoms), the $G_0W_0$ calculation takes 2.9~h on 18 nodes (2304 cores), i.e., 6705 core hours, compared to 133\,616 core hours without cutoffs and grid optimization. For comparison, the tensor-based algorithm required 34\,300 core hours for the same nanographene and basis set,\cite{Pasquier2026} but with looser numerical settings (15 instead of 30 time and frequency points, $r_\text{c}=7$ instead of 14~\AA, and $\epsilon=10^{-8}$ instead of $10^{-10}$) and on newer hardware (AMD EPYC 9655). In that calculation, the polarizability, the screened interaction, and the correlation self-energy, whose cost grows linearly with the number of time and frequency points, account for 88\% of the $G_0W_0$ time. With 30 points, we therefore estimate about 64\,000 core hours for the tensor-based algorithm, i.e., almost ten times the cost of RI-RS-Opt, without even accounting for the tighter $r_\text{c}$ and $\epsilon$ used here or for the newer hardware of Ref.~\onlinecite{Pasquier2026}.

The cost of the individual steps of RI-RS-Opt is shown in Figure~\ref{fig:size}d. The computation of the fitting coefficients $Z_{lP}$ scales almost linearly ($L^{1.2}$) once the nanographene is longer than the sphere diameter, and for $L=512$ it accounts for less than 1\% of the cost. The grid optimization also scales almost linearly ($L^{1.2}$) and accounts for 14\% of the cost for $L=32$. The polarizability and the self-energy scale as $L^{1.8}$ for the three largest systems. Their contractions over the grid are sparse, but both steps contain the dense construction of the AO Green's function $G_{\mu\nu}(i\tau)$ from the MO coefficients, which scales as $L^{2.4}$ and accounts for about 70\% of the cost of the polarizability and 40\% of the cost of the correlation self-energy for $L=512$. The computation of the screened Coulomb interaction $W$ and the quasiparticle step, in which the KS matrix is diagonalized and the self-energy is transformed to the MO basis for all states and analytically continued, are dense operations. They are negligible for small systems but scale as $L^{2.6}$ and $L^{2.4}$ for the largest ones. For $L=512$, these two steps account for 42\% and 29\% of the $G_0W_0$ cost, followed by the exchange and correlation self-energy (17\%), the polarizability (9\%), and the grid optimization (1\%). For the largest systems, the dense steps are therefore the bottleneck of RI-RS. 

\begin{figure}[t]
\centering
\includegraphics[width=\linewidth]{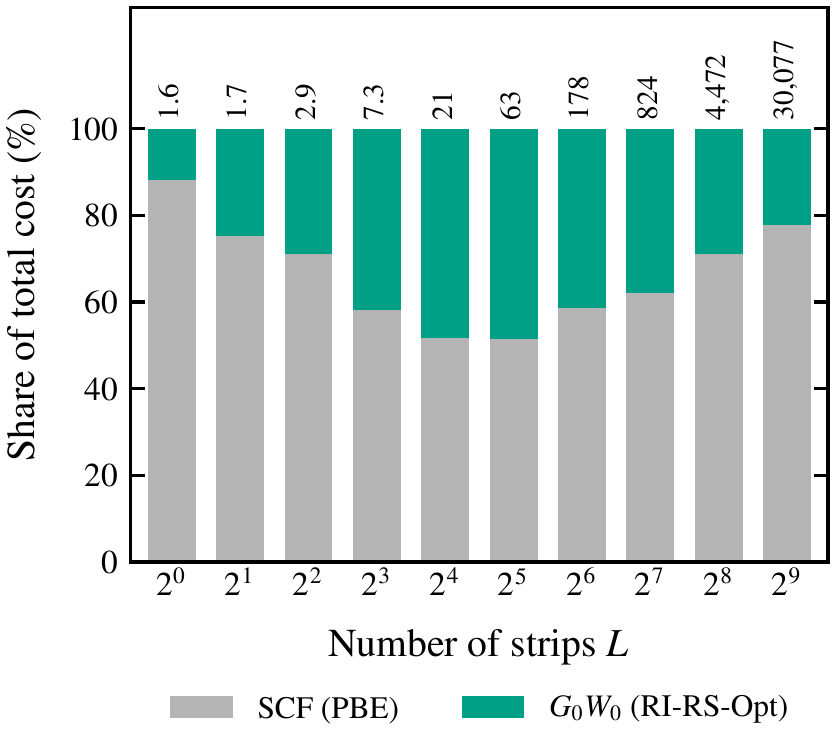}
\caption{Share of the PBE SCF calculation (gray) and of the $G_0W_0$ calculation with RI-RS-Opt (green) in the total computational cost of a $G_0W_0$+H@PBE calculation on nanographenes with $L$ strips. The number above each bar is the total cost (SCF + $G_0W_0$) in core hours; the $G_0W_0$ part is the cost of RI-RS-Opt in Figure~\ref{fig:size}c.}
\label{fig:scf}
\end{figure}

Figure~\ref{fig:scf} compares the cost of the $G_0W_0$ calculation with that of the PBE self-consistent field (SCF) calculation it starts from. The SCF calculation is started from scratch and uses dense diagonalization of the KS matrix with Fermi--Dirac smearing, which yields all occupied and virtual KS states required by $G_0W_0$ but scales as $O(N^3)$; its cost is the cost of the SCF iterations. For all nanographenes, the $G_0W_0$ calculation with RI-RS-Opt is cheaper than the SCF calculation; its share of the total cost is largest for $L=16$ and 32 (48\% and 49\%). The SCF calculation scales as $L^{2.8}$ for the three largest nanographenes, compared to $L^{2.2}$ for $G_0W_0$, and for $L=512$ the $G_0W_0$ calculation accounts for only 22\% of the total cost (6705 of 30\,077 core hours). A $G_0W_0$ calculation with RI-RS-Opt therefore adds only a moderate overhead to the underlying DFT calculation. The cost of the SCF calculation could be reduced with the low-scaling SCF methods available in CP2K, such as the orbital transformation method\cite{VandeVondele2003} or linear-scaling DFT,\cite{VandeVondele2012} which, however, do not provide the virtual KS states; combining them with RI-RS requires a Green's function that is evaluated without explicit virtual states and is left for future work.


\section{Conclusions}
\label{sec:conclusions}

We have presented a low-scaling $G_0W_0$ algorithm for molecules that factorizes the three-center Coulomb integrals of the RI with the truncated Coulomb metric on a compact set of atom-centered real-space grid points (RI-RS). The polarizability and the self-energy are evaluated as products of sparse matrices in the grid representation, and the fitting coefficients are obtained from independent local fits for every atom. Real-space cutoffs on the AOs and on the Green's function, together with grids optimized for the system at hand, make all grid quantities sparse, such that the contractions for the polarizability and the self-energy involve only $O(N)$ non-zero elements. For the GW100 and ACC24 benchmark sets, RI-RS without cutoffs agrees with the tensor-based low-scaling algorithm in CP2K within 1 and 6~meV, respectively, and has a mean absolute error of at most 9~meV with respect to FHI-aims. For nanographenes with the def2-TZVP and aug-cc-pVDZ basis sets, the HOMO and LUMO energies agree with FHI-aims within 9~meV. With cutoffs and optimized grids (RI-RS-Opt), the HOMO--LUMO gap of the nanographenes changes by at most 22~meV.

For nanographenes with up to 9224 atoms, the cost of $G_0W_0$ with RI-RS-Opt grows as $L^{2.2}$ with the length $L$ of the nanographene for the largest systems. RI-RS-Opt is 40 times faster than the tensor-based algorithm for a nanographene with 584 atoms and the same basis set, and RI-RS is 34 times faster for 80 atoms with the aug-cc-pVDZ basis set. The $G_0W_0$ calculation of the nanographene with 9224 atoms requires 6705 core hours, which is less than the PBE SCF calculation it starts from. The computation of the fitting coefficients scales almost linearly, and the polarizability and the self-energy scale as $L^{1.8}$ for the largest systems, limited by the dense construction of the AO Green's function.

For the largest systems, the most expensive step is the dense $O(N^3)$ computation of the screened Coulomb interaction in the auxiliary basis, which requires the inversion of the dielectric matrix at each imaginary frequency. Reducing its cost, for example by exploiting the locality of the screened interaction, is the next step toward larger systems. Since the grid representation of the Green's function and of the screened interaction is not specific to $G_0W_0$, the approach can be directly carried over to eigenvalue-self-consistent $GW$ and to the Bethe--Salpeter equation for optical excitations of large molecules and nanostructures.\cite{Graml2026a} Moreover, the atom-centered grids and the atom-local fits of RI-RS do not depend on the boundary conditions. Since the tensor-based low-scaling $GW$ algorithm in CP2K is already available for periodic systems,\cite{Graml2024} we plan to extend RI-RS to periodic systems with $k$-point sampling, which would bring large-scale $GW$ calculations of, e.g., defects, surfaces, and two-dimensional heterostructures within reach.


\section*{Supporting Information}
Computational details; dependence of the ACC24 quasiparticle energies on the Tikhonov parameter; convergence of the RI-RS-Opt $G_0W_0$ gap with respect to the numerical parameters; comparison of RI-RS and FHI-aims for nanographenes with the def2-TZVP and aug-cc-pVDZ basis sets, with and without the Hedin shift; $G_0W_0$ cost and number of cores of the nanographene calculations (PDF).

\section*{Data Availability Statement}
The RI-RS $G_0W_0$ implementation is freely available as part of the open-source CP2K package.\cite{cp2k} The atomic geometries, input and output files, tables, and plotting scripts are available on GitHub.\cite{TyagiGitHub2026}

\section*{Acknowledgments}We thank Dorothea Golze, Antonio Delesma, and R\'emi Pasquier for helpful discussions. We acknowledge funding by the Deutsche Forschungsgemeinschaft (DFG, German Research Foundation) through the Emmy Noether Programme (project 503985532) and Research Training Group 2905 (project 502572516). We thank the state of Bavaria for support through the KONWIHR software initiative. The authors gratefully acknowledge computing time on Noctua~2 and Otus at the NHR Center Paderborn Center for Parallel Computing (PC\textsuperscript{2}).\cite{Bauer2024,Ehtesabi2025} This center is jointly supported by the Federal Ministry of Research, Technology and Space and the state governments participating in the National High-Performance Computing (NHR) joint funding program.

\section*{Conflicts of Interest}
The authors have no conflicts to disclose.

\section*{References}

\bibliography{references}

\end{document}


\title{Supporting Information for ``Low-Scaling $G_0W_0$ with Real-Space Resolution of the Identity for Thousands of Atoms''}

\author{Ritaj Tyagi}
\email{ritaj.tyagi@physik.uni-regensburg.de}
\affiliation{\mbox{Institute of Theoretical Physics and Regensburg Center for Ultrafast Nanoscopy (RUN),} \mbox{University of Regensburg, 93053 Regensburg, Germany}}
\author{Maximilian Graml}
\affiliation{\mbox{Institute of Theoretical Physics and Regensburg Center for Ultrafast Nanoscopy (RUN),} \mbox{University of Regensburg, 93053 Regensburg, Germany}}
\author{Jan Wilhelm}
\email{jan.wilhelm@physik.uni-regensburg.de}
\affiliation{\mbox{Institute of Theoretical Physics and Regensburg Center for Ultrafast Nanoscopy (RUN),} \mbox{University of Regensburg, 93053 Regensburg, Germany}}
\affiliation{\mbox{Halle-Berlin-Regensburg Cluster of Excellence CCE,} \mbox{University of Regensburg, 93053 Regensburg, Germany}}

\maketitle

\section{Computational details}
\label{SI:sec:compdetails}

\textbf{CP2K.} All CP2K calculations were carried out with the development version of CP2K 2026.2 in the GAPW scheme. The tensor-based and RI-RS calculations without grid optimization use git revision 0e87843579. The RI-RS-Opt calculations (Figures~3--5 of the main text and Figure~\ref{SI:fig:convergence}) use the later revision b9813aeb56, in which the grid optimization is about 20 times faster. In addition, two dense steps are faster in this revision: the construction of the AO Green's function, which is part of the polarizability and self-energy steps (about two times), and the computation of the screened Coulomb interaction (1.4 to 2 times). The sparse contractions for the polarizability and the self-energy are unchanged, and the two dense steps account for less than 5\% of the cost of RI-RS without cutoffs. For the ten nanographenes, the RI-RS-Opt HOMO--LUMO gaps from the two revisions differ by at most 7~meV; the input and output files of both revisions are part of the data repository. The plane-wave cutoff is 600~Ry (relative cutoff 60~Ry), the KS states are occupied according to a Fermi--Dirac distribution with an electronic temperature of 100~K, and the cutoff radius of the truncated Coulomb metric is $r_\text{c}=14$~\AA\ for all calculations. For He and H$_2$ of GW100, whose minimax time and frequency grids span a very small energy range, the regularization of the minimax grids is switched off. A Pad\'e model with $n$ parameters interpolates the correlation self-energy at $n\leq16$ imaginary frequencies, which are selected from the frequency points below 10~eV, and the quasiparticle equation is solved with Newton's method. Revision 0e87843579 uses a single Pad\'e model with 16 parameters. In revision b9813aeb56, the quasiparticle equation is solved with seven Pad\'e models with 16 to 10 parameters, and for every state the three central values of the resulting correlation self-energy are averaged. For the molecular benchmark sets and the comparison with FHI-aims, no fixed $r_\text{AO}$, no cutoff $r_W$, and no grid optimization are applied, i.e., the AO cutoff is the atom-dependent $r_\text{AO}(A)$ defined in the main text. In the setup RI-RS-Opt, every atom carries six grid points per AO (54 points for C and 36 for H with aug-SZV-MOLOPT-ae-mini), and their positions are optimized by minimizing the fit error of the three-center integrals of atomic clusters with radius 3~\AA\ with L-BFGS-B (at most 200 evaluations of the fit error and its gradient). \\

\textbf{FHI-aims.} Reference calculations were carried out with FHI-aims (version 260530) with the same Gaussian orbital basis sets as in CP2K, the RI-V auxiliary basis generated by FHI-aims (product basis threshold $10^{-5}$), and a non-relativistic all-electron Hamiltonian. For GW100 and ACC24, the self-energy of the frontier orbitals is computed with contour deformation with 600 frequency points. For all nanographenes, the self-energy is analytically continued with a Pad\'e model with 16 parameters from 100 imaginary frequencies. For $L=1$, we additionally applied contour deformation (600 frequency points); the HOMO and LUMO energies from contour deformation and analytic continuation differ by at most 0.2~meV (Table~\ref{SI:tab:L1}, in which the values are rounded to 1~meV). \\

\textbf{Systems.} Of the 100 molecules of GW100, we use the 93 molecules that contain only elements up to Kr, because the real-space grids of Duchemin and Blase are available only for elements up to the fourth row of the periodic table; the seven molecules with fifth-row elements (Xe, Rb$_2$, I$_2$, C$_2$H$_3$I, CI$_4$, AlI$_3$, Ag$_2$) are excluded. ACC24 contains 24 organic acceptor molecules. In the nanographenes C$_{14L}$H$_{4L+8}$, the central carbon atom of each zigzag edge carries two hydrogen atoms to avoid magnetic edge states. The auxiliary basis sets are def2-TZVP-RIFIT\cite{Weigend1998} for def2-TZVP,\cite{Weigend2005} aug-cc-pVDZ-RIFIT\cite{Weigend2002} for aug-cc-pVDZ,\cite{Dunning1989,ccpvtzbasis} and RI\_aug-SZV-MOLOPT-ae-mini\_tier1 for aug-SZV-MOLOPT-ae-mini;\cite{Pasquier2026} the basis set files are part of the data repository. For $L=512$, the aug-SZV-MOLOPT-ae-mini basis comprises 76\,848 AOs and 82\,960 auxiliary functions. The calculations for the size scaling of the nanographenes were run with 8 MPI processes and 16 OpenMP threads per node on 1 to 18 nodes of Noctua~2 (two 64-core AMD EPYC 7763 processors per node), increasing the number of nodes with system size; the cost and the number of cores of every calculation are listed in Table~\ref{SI:tab:cores}. The cost of the SCF in Figure~5 of the main text is the wall time of the SCF iterations multiplied by the number of cores.

\section{Tikhonov regularization}

\begin{figure}[H]
\centering
\includegraphics[width=0.85\linewidth]{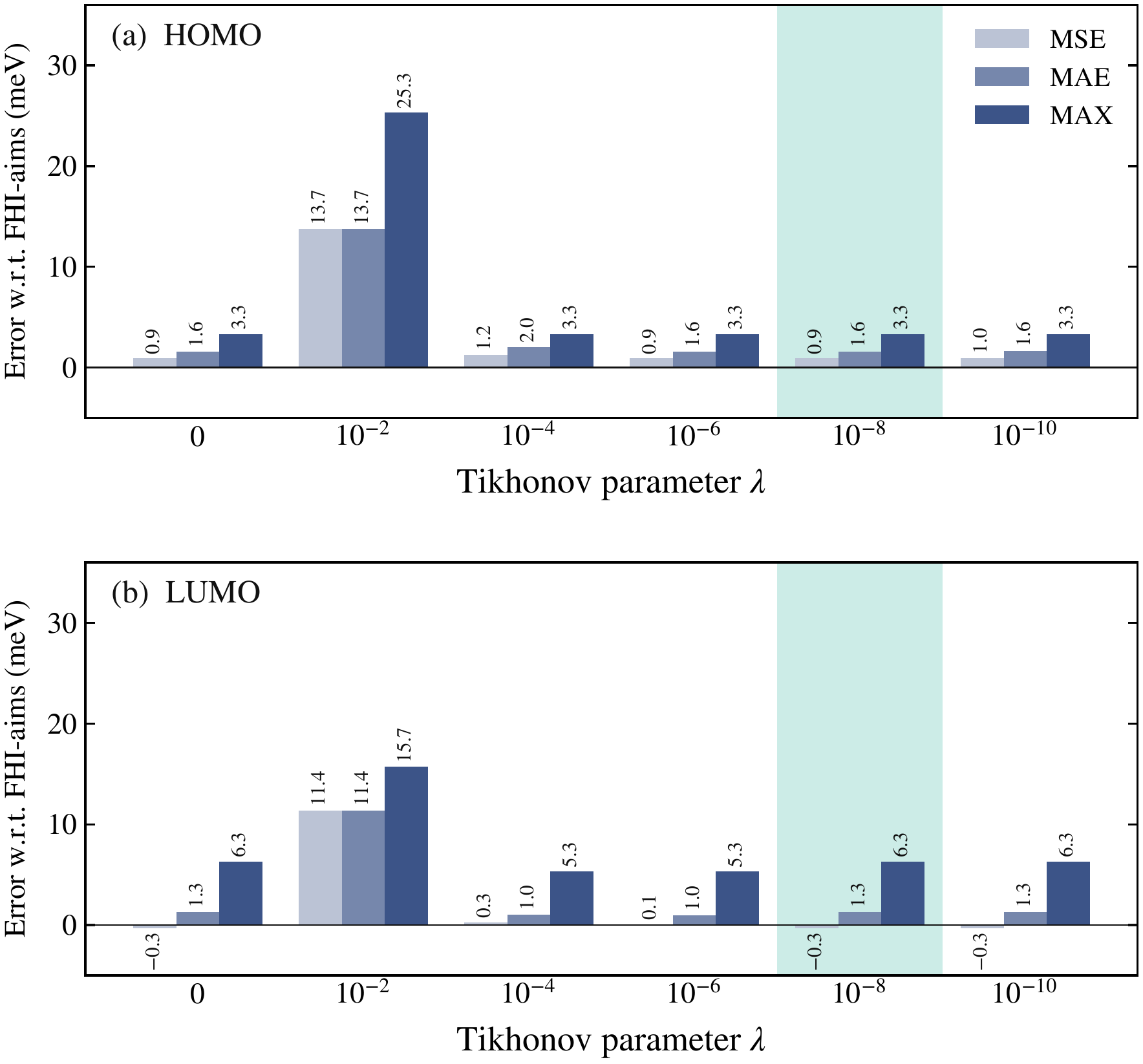}
\caption{Mean signed (MSE), mean absolute (MAE), and maximum absolute (MAX) error of the RI-RS $G_0W_0$@PBE0 (a) HOMO and (b) LUMO energies of the ACC24 set with respect to FHI-aims (CD-$G_0W_0$) as a function of the Tikhonov parameter $\lambda$ (def2-TZVP). $\lambda=0$ denotes the fit without regularization. The green band marks the default $\lambda=10^{-8}$ used in all other calculations, and the number above (or below) each bar gives its value in meV.}
\label{SI:fig:tikhonov}
\end{figure}

\clearpage
\section{Convergence of the numerical parameters}

\begin{figure}[H]
\centering
\includegraphics[width=\linewidth]{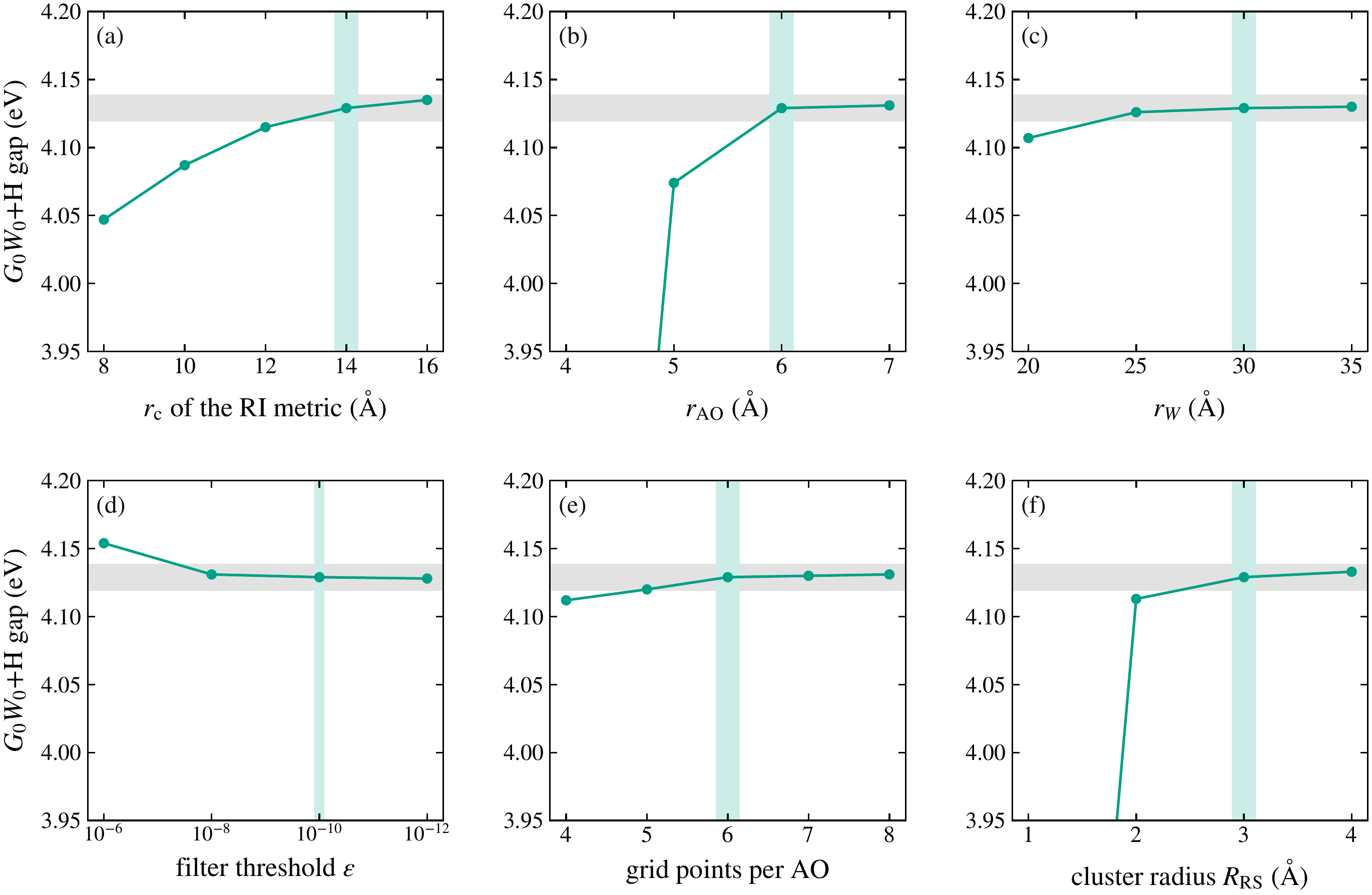}
\caption{Convergence of the RI-RS-Opt $G_0W_0$+H@PBE HOMO--LUMO gap for the nanographene with $L=16$ (296 atoms, 69~\AA\ long, aug-SZV-MOLOPT-ae-mini). One parameter is varied at a time, and all others are kept at the values used for the nanographenes in the main text: (a) cutoff radius $r_\text{c}$ of the truncated Coulomb metric; (b) AO cutoff $r_\text{AO}$; (c) cutoff $r_W$ on the Green's function at the grid points; (d) filter threshold $\epsilon$; (e) number of grid points per AO; (f) radius $R_\text{RS}$ of the atomic clusters in the grid optimization. The green bands mark these values ($r_\text{c}=14$~\AA, $r_\text{AO}=6$~\AA, $r_W=30$~\AA, $\epsilon=10^{-10}$, six points per AO, $R_\text{RS}=3$~\AA), and the gray bands a deviation of $\pm10$~meV from the gap obtained with these values (4.129~eV). For $r_\text{AO}=4$~\AA\ and a cluster radius of 1~\AA, the gaps (3.20 and 3.21~eV, respectively) lie below the plotted range.}
\label{SI:fig:convergence}
\end{figure}

\clearpage
\section{Comparison with FHI-aims for nanographenes}

\begin{table}[H]
\caption{$G_0W_0$@PBE HOMO and LUMO energies and HOMO--LUMO gap of the nanographene with $L=1$ (C$_{14}$H$_{12}$) from FHI-aims with contour deformation (CD) and analytic continuation (AC), and from CP2K RI-RS. All values are in eV.}
\label{SI:tab:L1}
\begin{ruledtabular}
\begin{tabular}{llccc}
Basis set & Method & HOMO & LUMO & Gap \\
\hline
\multirow{3}{*}{def2-TZVP}   & FHI-aims CD & $-7.553$ & 0.496 & 8.049 \\
                             & FHI-aims AC & $-7.553$ & 0.497 & 8.049 \\
                             & CP2K RI-RS  & $-7.554$ & 0.495 & 8.049 \\
\hline
\multirow{3}{*}{aug-cc-pVDZ} & FHI-aims CD & $-7.315$ & 0.613 & 7.927 \\
                             & FHI-aims AC & $-7.314$ & 0.613 & 7.927 \\
                             & CP2K RI-RS  & $-7.323$ & 0.614 & 7.937 \\
\end{tabular}
\end{ruledtabular}
\end{table}

\begin{table}[H]
\caption{$G_0W_0$@PBE HOMO and LUMO energies and HOMO--LUMO gap of nanographenes with $L=1,2,4,8$ strips from FHI-aims (AC) and CP2K RI-RS with the def2-TZVP and aug-cc-pVDZ basis sets. All values are in eV.}
\label{SI:tab:pbe}
\begin{ruledtabular}
\begin{tabular}{lccccccc}
 & & \multicolumn{3}{c}{FHI-aims} & \multicolumn{3}{c}{CP2K RI-RS} \\
Basis set & $L$ & HOMO & LUMO & Gap & HOMO & LUMO & Gap \\
\hline
\multirow{4}{*}{def2-TZVP}   & 1 & $-7.553$ & 0.497 & 8.049 & $-7.554$ & 0.495 & 8.049 \\
                             & 2 & $-6.267$ & $-0.477$ & 5.790 & $-6.268$ & $-0.478$ & 5.790 \\
                             & 4 & $-5.747$ & $-1.469$ & 4.278 & $-5.746$ & $-1.471$ & 4.275 \\
                             & 8 & $-5.530$ & $-1.914$ & 3.616 & $-5.533$ & $-1.921$ & 3.612 \\
\hline
\multirow{4}{*}{aug-cc-pVDZ} & 1 & $-7.314$ & 0.613 & 7.927 & $-7.323$ & 0.614 & 7.937 \\
                             & 2 & $-6.016$ & $-0.308$ & 5.708 & $-6.016$ & $-0.313$ & 5.703 \\
                             & 4 & $-5.505$ & $-1.221$ & 4.284 & $-5.502$ & $-1.223$ & 4.279 \\
                             & 8 & $-5.301$ & $-1.669$ & 3.632 & $-5.298$ & $-1.676$ & 3.622 \\
\end{tabular}
\end{ruledtabular}
\end{table}

\begin{table}[H]
\caption{$G_0W_0$+H@PBE HOMO and LUMO energies and HOMO--LUMO gap of nanographenes with $L=1,2,4,8$ strips from FHI-aims (AC) and CP2K RI-RS with the aug-cc-pVDZ basis set. All values are in eV.}
\label{SI:tab:hedin}
\begin{ruledtabular}
\begin{tabular}{ccccccc}
 & \multicolumn{3}{c}{FHI-aims} & \multicolumn{3}{c}{CP2K RI-RS} \\
$L$ & HOMO & LUMO & Gap & HOMO & LUMO & Gap \\
\hline
1 & $-7.755$ & 0.783    & 8.539 & $-7.755$ & 0.776 & 8.531 \\
2 & $-6.364$ & 0.134    & 6.498 & $-6.362$ & 0.135 & 6.497 \\
4 & $-5.798$ & $-0.755$ & 5.043 & $-5.797$ & $-0.754$ & 5.043 \\
8 & $-5.563$ & $-1.192$ & 4.371 & $-5.561$ & $-1.193$ & 4.368 \\
\end{tabular}
\end{ruledtabular}
\end{table}

\section{Computational cost and number of cores}

\begin{table}[H]
\caption{$G_0W_0$ cost in core hours and, in parentheses, number of cores used for the $G_0W_0$+H@PBE calculations on nanographenes with $L$ strips in Figure~4 of the main text (128 cores per node). The cost is the wall time of the $GW$ routine multiplied by the number of cores, as plotted in Figure~4c.}
\label{SI:tab:cores}
\begin{ruledtabular}
\begin{tabular}{rccccc}
 & \multicolumn{2}{c}{aug-cc-pVDZ} & \multicolumn{3}{c}{aug-SZV-MOLOPT-ae-mini} \\
\cline{2-3}\cline{4-6}
$L$ & Tensor-based & RI-RS & Tensor-based & RI-RS & RI-RS-Opt \\
\hline
1 & 7.4 (128) & 0.8 (128) & 0.3 (128) & 0.4 (128) & 0.2 (128) \\
2 & 51.7 (128) & 4.8 (128) & 1.4 (128) & 1.5 (128) & 0.4 (128) \\
4 & 661 (256) & 19.3 (128) & 8.9 (128) & 7.9 (128) & 0.8 (128) \\
8 & -- & 129 (256) & 63.2 (256) & 60.6 (256) & 3.1 (256) \\
16 & -- & 533 (512) & 290 (512) & 224 (512) & 10.1 (512) \\
32 & -- & -- & 1214 (1536) & 611 (1024) & 30.5 (1024) \\
64 & -- & -- & -- & 1472 (1024) & 73.7 (1024) \\
128 & -- & -- & -- & 5617 (1536) & 312 (1536) \\
256 & -- & -- & -- & 20\,254 (2048) & 1288 (2048) \\
512 & -- & -- & -- & 133\,616 (2304) & 6705 (2304) \\
\end{tabular}
\end{ruledtabular}
\end{table}

\newpage
\section*{References}
\bibliography{references}